\documentclass{vgtc}                          

\graphicspath{{figures/}{pictures/}{images/}{./}} 

\usepackage{times}                     

\usepackage{tabu}                      
\usepackage{booktabs}                  
\usepackage{lipsum}                    
\usepackage{mwe}                       

\usepackage{balance}

\usepackage{mathptmx}                  

\onlineid{0}

\vgtccategory{Research}

\vgtcinsertpkg

\title{XR and AI for Sustainable Building Renovation:
An Integrated Measure--Model--Make Approach}

\author{ Gottfried Hofmann \thanks{e-mail: gottfried.hofmann@hs-coburg.de}\\ %
        \scriptsize Coburg University of Applied Sciences and Arts
\and Albert Brandt\thanks{e-mail: Albert.Brandt@stud.hs-coburg.de}\\ %
     \scriptsize Coburg University of Applied Sciences and Arts %
\and Daniel Ocks\thanks{e-mail: daniel.ocks@stud.hs-coburg.de}\\ %
     \scriptsize Coburg University of Applied Sciences and Arts %
\and Pascal Orovec\thanks{e-mail: Pascal.Orovec@stud.hs-coburg.de}\\ %
     \scriptsize Coburg University of Applied Sciences and Arts %
\and Simon Trost\thanks{e-mail: Simon.Trost@stud.hs-coburg.de}\\ %
     \scriptsize Coburg University of Applied Sciences and Arts %
\and Lilli Schmidt\thanks{e-mail: lilli.schmidt@hs-coburg.de}\\ %
     \scriptsize Coburg University of Applied Sciences and Arts %
\and Alexandra Troi\thanks{e-mail: alexandra.troi@hs-coburg.de}\\ %
     \scriptsize Coburg University of Applied Sciences and Arts %
\and Jens Grubert\thanks{e-mail: jens.grubert@hs-coburg.de}\\ %
     \scriptsize Coburg University of Applied Sciences and Arts %
}

\teaser{
    \centering
    \includegraphics[width=0.9\linewidth]{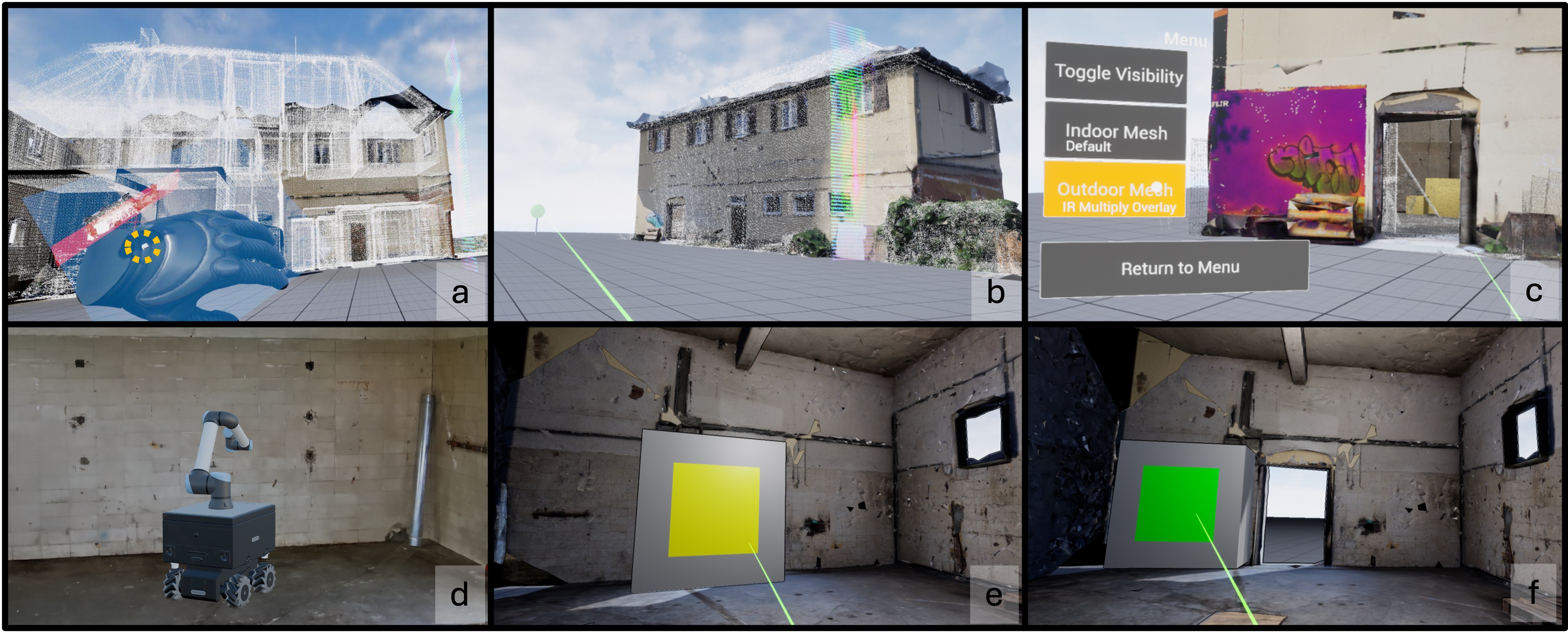}
    \caption{(a) Through a wrist-mounted World in Miniature  a three-dimensional cutting plane applied to the building is controlled. The cube on the miniature indicates the user's  current position (orange dotted circle). (b) Temporal measurements from 69 façade locations are represented as ribbons. (c) Infrared façade measurements mapped onto the building mesh using multiplicative blending. (d) Registered Gaussian-splat representation with a model of the planned mobile robotic system. (e) Manual placement of the virtual U-value measurement
    device. The sensing area overlaps a doorway and is marked as unsuitable. (f) the sensing area is fully supported by the wall surface and is marked as geometrically valid. The grey border
    represents the surrounding insulation layer.}
    \label{fig:teaser}
    }

\abstract{

Sustainable renovation of existing buildings requires the integration of heterogeneous geometric, thermal, and sensor data with expert knowledge and physical renovation processes. This paper presents an approach combining Extended Reality (XR) and Artificial Intelligence (AI), structured around the stages \emph{Measure}, \emph{Model}, and \emph{Make}. Multimodal building data are integrated into a digital twin that combines point clouds, meshes, computer-aided design (CAD) models, Gaussian splats, and spatial measurements. An immersive interface enables experts to inspect these representations, navigate building-scale environments, visualize temporal data, and perform spatial planning tasks. We report on a current Virtual Reality (VR) demonstrator for constrained placement of a virtual thermal transmittance  (U-value) measurement device. The system projects the device onto wall surfaces and evaluates geometric support against measured building geometry. We further outline a planned mixed-initiative workflow in which an AI assistant generates and ranks candidate measurement plans, while deterministic functions verify explicit geometric and data-dependent constraints. Experts review, modify, and approve the proposed plans in XR. The approach is intended to connect diagnostic measurement, AI-assisted planning, and the later planning of robotic renovation processes within a shared spatial environment.

}


\begin{document}


\firstsection{Introduction}

\maketitle

Improving the energy performance of existing buildings requires decisions based on heterogeneous and often incomplete information. Geometric surveys, architectural models, thermal measurements, material properties, and time-dependent sensor data describe different aspects of a building and may differ in resolution, accuracy, and spatial coverage. These challenges are particularly pronounced for older buildings, where walls and floors deviate from idealized plans, structural elements may be undocumented, and local surface conditions influence both measurements and renovation procedures. Planning therefore requires a combination of measured geometry, building-physics data, and expert knowledge.

The project \textsc{4C}: \textit{CollaborAItive Construction Campus Coburg} investigates an integrated workflow for sustainable building renovation structured around three stages: \emph{Measure}, \emph{Model}, and \emph{Make}. The \emph{Measure} stage captures the geometry and condition of existing buildings using methods such as Light detection and ranging (LiDAR) scanning, photogrammetry, thermal imaging, and distributed sensing. The \emph{Model} stage integrates these data into digital building twins and uses artificial intelligence to support analysis and renovation planning. The \emph{Make} stage transfers reviewed plans to physical processes, including robot-assisted material application. Information also flows back from planning and execution to the digital twin, allowing measurements, models, and planned actions to be compared within a shared spatial reference.

Extended reality (XR), with its incarnations of Augmented and Virtual Reality (AR/VR) can provide an expert-facing interface across these stages. Different tasks require different representations: point clouds retain measured geometric deviations, computer-aided design (CAD) models provide semantic and planar reference surfaces, meshes support data overlays and collision queries, and Gaussian splats provide photorealistic visual context~\cite{kerbl20233d}. Spatial measurements and temporal sensor data can be registered with these representations and inspected directly at their locations in the building. The same environment can support the review of measurement plans and simulated robotic actions before they are transferred to the physical site. XR therefore serves as a common interaction space for building specialists, sensing experts, AI components, and robotic systems \cite{grubert2026xrmediation}.

Artificial Intelligence (AI) is intended to support this workflow by interpreting heterogeneous project information, generating alternative measurement or renovation plans, and ranking candidates according to task-specific criteria. Deterministic procedures remain responsible for verifiable checks such as geometric support, collisions, exclusion zones, and threshold tests. Experts inspect the resulting candidates in XR, review the underlying measurements, adjust planning criteria, and approve or reject proposed actions. This mixed-initiative approach combines AI-supported search and
planning with spatial expert assessment, with experts retaining
decision authority~\cite{horvitz1999principles}.

This paper presents the XR--AI research agenda of the \textsc{4C} project and an early immersive demonstrator. The current system combines registered CAD models, point clouds, meshes, Gaussian splats, and spatial measurement data. It supports task-dependent layer selection, building-scale navigation, cross-sectional inspection, and constrained placement of virtual measurement devices. We use the planning of thermal-transmittance (U-value) measurements~\cite{nardi2023situ} as an example of the transition from manual XR interaction toward AI-assisted candidate generation and expert review. We further outline how reviewed plans can be connected to robot simulation and identify research questions for evaluating decision quality, workload, uncertainty communication, and human--AI collaboration.

\section{An Integrated Measure--Model--Make Approach}

The project connects building diagnostics, digital modelling, and physical renovation through the three stages \emph{Measure}, \emph{Model}, and \emph{Make}. The stages form an iterative workflow in which measurements, models, plans, and execution results update one another. Measurements update the digital building twin, modelling results can reveal where additional observations are required, and information from simulation or execution is returned to the shared building representation. XR provides a common spatial interface across these activities, while AI supports the interpretation and planning tasks that involve heterogeneous data and competing criteria.

\subsection{Measure: Capturing Geometry and Building State}

The \emph{Measure} stage captures both the geometry and the condition of an existing building. LiDAR scanning and photogrammetry provide spatial representations of façades, rooms, and structural elements. These data are complemented by thermal images, temperature and humidity measurements, material information, and application-specific observations such as heat-flow measurements or indicators of moisture and structural condition. Some measurements describe continuous surfaces, whereas others are associated with individual locations or repeated observations over time.

The resulting data differ in spatial resolution, temporal coverage, and uncertainty. A point cloud may represent local geometric deviations accurately while providing little semantic information. A CAD or building-information model describes walls, openings, and rooms, but often reflects idealized geometry. Thermal and other diagnostic measurements may cover only selected areas or depend on environmental conditions during acquisition. The project therefore treats these sources as complementary evidence registered within a common coordinate system.

Measurement planning is itself part of the research problem. Sensor locations must satisfy geometric, physical, and procedural requirements, while the available building data may remain incomplete. The digital twin can support experts in identifying suitable locations, documenting the rationale for a measurement plan, and determining where additional data should be collected.

\subsection{Model: Integrating Data for Immersive and AI-Assisted Planning}

The \emph{Model} stage integrates the acquired information into a multimodal digital building twin. The project uses several registered representations because no single format supports all relevant tasks. Point clouds retain measured surface deviations, meshes provide surfaces for visualization and geometric queries, CAD models contribute semantic structure and planar reference surfaces, and Gaussian splats provide photorealistic context~\cite{kerbl20233d}. Spatial and temporal measurements are linked to these representations and can be displayed at their corresponding locations, for example as mapped textures, point-based annotations, or time-dependent visualizations~\cite{nouri2022improving}.

XR enables experts to inspect these data at building scale, compare alternative representations, and relate measurements to architectural and geometric features. The visualized representation can be adapted to the task: diagnostic inspection may emphasize measured geometry and sensor data, whereas manipulation and planning may rely on semantic CAD surfaces and simplified collision geometry.

The planned AI architecture extends this digital twin with mixed-initiative planning support. Local multimodal models will be combined with retrieval from project documentation and structured information associated with the building. The AI component can translate expert goals into planning criteria, retrieve relevant constraints, generate alternative measurement or renovation plans, and summarize the evidence supporting individual proposals. Deterministic functions remain responsible for checks that can be evaluated directly, including collision tests, support-area calculations, exclusion zones, and threshold-based evaluations.

The AI assistant coordinates information and proposes alternatives,
while domain-specific simulations and deterministic functions
provide geometric validation. Its outputs are returned to the XR environment together with the applied criteria, supporting data, and remaining uncertainties. Experts can inspect the proposals in context, revise constraints, and select or modify a candidate.

\subsection{Make: Reviewing Plans Before Physical Execution}

In the envisioned workflow, the \emph{Make} stage transfers reviewed
planning results to physical renovation processes. One project
focus is a mobile robotic system for applying insulation or other
materials to existing façades. Robot configurations and simulated
trajectories will be registered with the same building coordinate
system used by the immersive digital twin. This will allow planned
motions and work areas to be reviewed together with captured
geometry and diagnostic information, e.g., by investigating robot reachability of certain wall or ceiling parts (c.f. \cite{hauck2025reachvox}).

The current demonstrator visualizes a Gaussian splat
representation together with a model of the planned robotic
system. The Gaussian splat provides visual context. Dedicated
geometric representations will support collision checking and
robot simulation in the planned integration. Simulated trajectories
will subsequently be transferred into XR so that experts can inspect
reachability, clearances, and the relation between planned material
application and measured building conditions. Execution and
quality-control data can then update the digital twin and inform
further measurements or plan revisions.

\section{Current VR Demonstrator}

The current VR demonstrator implements selected parts of the proposed workflow for an existing building. It brings several registered representations and spatial measurement datasets into a common environment and provides interaction techniques for building-scale inspection and measurement planning. The demonstrator currently focuses on manual expert interaction. AI-supported candidate generation and the transfer of simulated robot trajectories will be addressed in subsequent project stages.

\subsection{Task-Dependent Building Representations}

The demonstrator combines complementary representations of the building. A LiDAR point cloud retains measured surface deviations and local geometric details. A high-resolution mesh provides a continuous surface for displaying spatial measurements, while a simplified mesh supports collision queries and interactive manipulation. An idealized CAD model contributes semantic structure and planar reference surfaces. Finally, a Gaussian-splat representation provides photorealistic visual context.

Users can activate and combine these representations according to the current task. For example, a point cloud can be overlaid with a mesh to compare measured geometry with a continuous surface representation. Eye-Dome Lighting (EDL) is applied to point clouds and meshes to emphasize contours and depth discontinuities~\cite{boucheny2011eyedome}.
The CAD model can be shown alongside the measured geometry to reveal deviations between the planned and as-built building state.

Surface-related measurements are mapped onto the high-resolution mesh or the CAD model, see Figure~\ref{fig:teaser}(c). The demonstrator supports several rendering modes for combining measurement values with the underlying building texture. Additive blending preserves visual context while emphasizing high-intensity values, whereas multiplicative blending associates the measurement more closely with the appearance of the façade. The measurement data can also be displayed without the building texture when the values themselves are the primary focus.

Measurements that are associated with discrete spatial locations can be displayed as points, symbols, or volumetric regions. Repeated observations are represented as spatial ribbons whose visual properties encode changes over time, following our previous work on immersive analysis of façade measurements~\cite{nouri2022improving}. The current example contains measurements from 69 façade locations over 25 time steps, Figure~\ref{fig:teaser}(b). This representation allows users to inspect temporal patterns while retaining the spatial relationship between the measurements and the building.


The Gaussian splat representation can also be combined with registered models of planned equipment. Figure~\ref{fig:teaser}(d) shows an early configuration of the mobile robotic system within the captured building environment. At this stage, the figure supports the comparison of alternative robot configurations and their spatial scale. Later project stages will add simulated trajectories and planned work areas. The Gaussian splat supplies visual context, while collision checking and robotic simulation use dedicated geometric representations registered to the same coordinate system.


\subsection{Spatial Inspection and Interaction}

The demonstrator supports continuous locomotion and teleportation between predefined points of interest. The points connect interior rooms with relevant exterior façade locations and can be selected either directly through ray casting or from a menu. This allows experts to move between related inspection locations without manually traversing the complete building.

A wrist-mounted World in Miniature (WiM) provides an overview of the building and indicates the user's current location~\cite{stoakley1995virtual}, see Figure~\ref{fig:teaser}(a). The miniature also controls a three-dimensional cutting plane. Manipulating this plane on the WiM changes the corresponding section through the full-scale point cloud and mesh. Users can therefore inspect interior structures or remove occluding geometry while maintaining an overview of the building. We further plan to use the WiM for selecting occluded points of interest, building on previous work on miniature-based object selection~\cite{maslych2023toward,chen2025comparative}.


For wall-based planning tasks, the system combines unconstrained distance grabbing with surface-constrained manipulation. The user initially selects and moves an object through three-dimensional space. Once the object is associated with a wall, its position is projected onto the corresponding planar surface of the CAD model. The user can then move it along the wall while the system evaluates its relation to the measured geometry. This interaction reduces the rotational and positional instability associated with unconstrained remote manipulation~\cite{bowman1997evaluation}.

\subsection{U-Value Measurement Planning}

We use the placement of a thermal-transmittance (U-value) measurement device as an initial planning scenario~\cite{nardi2023situ}. The physical device has a defined sensing area surrounded by an insulation layer. The sensing area must be supported by the wall surface and should not overlap openings or other regions that would invalidate the measurement. Surface irregularities and local thermal conditions further restrict the available locations.

The demonstrator contains a dimensionally matched virtual model of the measurement device. A user can select the model through distance grabbing and attach it to a wall. Its movement is then constrained to the planar CAD surface, while the simplified mesh provides the measured geometry for evaluating wall support. The system separately checks the central sensing area and the surrounding insulation region because they impose different placement requirements.

Visual feedback communicates the result of the geometric check. If the sensing area overlaps an opening or lacks sufficient wall support, it is highlighted as unsuitable. If the complete sensing area is supported by the wall, the placement is marked as geometrically valid. Figure~\ref{fig:teaser}(e-f) shows both cases. Initial use of the demonstrator with the engineer responsible for the measurement device also indicated that its dimensions substantially limit the available placement regions, motivating the joint consideration of device design and measurement planning.


The current implementation evaluates geometric placement constraints. Planned extensions will incorporate infrared measurements and other diagnostic data, allowing candidate regions to be screened according to both geometric and building-physics criteria. The following section describes how an AI assistant could use these data to propose alternative locations while leaving verifiable constraint checks and final approval to the expert.

\section{Envisioned AI-Assisted Planning Workflow}

The next project stage will extend the demonstrator with mixed-initiative planning support. The initial application concerns the placement of U-value measurement devices, but the same workflow can later support other measurement and renovation tasks. The AI assistant will generate and rank candidate plans from building data, task descriptions, and expert-defined criteria. Deterministic functions will evaluate constraints that can be checked directly against the digital twin.

\subsection{Division of Responsibilities}

For the measurement-planning scenario, an envisioned scenario is as follows. The AI assistant receives a task description together with information retrieved from the digital twin and associated project documentation. Relevant inputs include eligible wall regions, device dimensions, measured surface geometry, thermal data, access requirements, and previously defined measurement objectives. The assistant can translate these inputs into a structured planning request, identify missing information, and propose alternative candidate locations.

The AI component is intended to support tasks that involve interpretation and trade-offs. These include relating natural-language instructions to available building data, prioritizing competing planning criteria, comparing alternative measurement strategies, and revising proposals in response to expert feedback. For example, an expert may prioritize spatial coverage, measurement comparability, accessibility, or the avoidance of thermally anomalous regions. The assistant can use these preferences to rank otherwise valid candidates.

Hard constraints remain implemented as deterministic functions. These functions verify whether the sensing area is fully supported by the wall, whether the device intersects an opening, whether sufficient clearance is available, and whether mapped measurement values satisfy specified thresholds. The AI assistant can invoke these functions during candidate generation, but it does not replace their results with model-based estimates. This separation makes the basis of a proposal easier to inspect and prevents geometrically invalid candidates from being presented as feasible plans.

The planned architecture will expose selected digital-twin queries and validation functions through a tool-based interface. This allows the AI assistant to request information about specific building regions, test candidate configurations, and refine a plan iteratively. The interface is independent of a particular language model or integration protocol and can therefore be adapted as the underlying AI components evolve.

\subsection{Expert Review in VR}

Each proposed candidate is returned to the XR environment with its position, orientation, ranking, and associated planning information. The interface should communicate which constraints have been satisfied, which criteria influenced the ranking, and which aspects remain uncertain. Supporting measurements and model regions can be highlighted directly in the building context.

Experts can inspect candidates at full scale, compare them with the point cloud, mesh, CAD model, and measurement overlays, and examine the data used to generate the recommendation. They can reject a candidate, move it manually, change planning criteria, or request alternatives. Modified candidates are evaluated again using the deterministic validation functions.

The workflow therefore supports iterative coordination between the expert, the AI assistant, and the digital twin. The AI component narrows the planning space and presents alternatives, while the expert remains responsible for interpreting uncertain building information and approving the final plan. The XR environment provides the spatial context needed to relate abstract criteria and measurement values to the physical building.

For the U-value scenario, a candidate proposal could include the geometrically valid sensing area, the relevant thermal measurements, detected exclusion regions, and an indication of missing or outdated data. If the available information is insufficient, the assistant should recommend an additional observation instead of producing an unsupported placement proposal.

\subsection{Research Questions and Evaluation}

The planned work addresses three research questions:
\textbf{RQ1:} How should heterogeneous and uncertain building
data be represented so that experts can assess them and AI-generated plans
in XR?
\textbf{RQ2:} Which spatial explanations and provenance
information help experts identify unsuitable or weakly supported design options and 
recommendations?
\textbf{RQ3:} How does XR-based and mixed-initiative planning affect decision
quality, task completion time, workload, and confidence?

Evaluation will proceed in several stages. Technical tests will first assess the registration of the different building representations and the correctness of geometric and threshold-based validation functions. An potential expert study could compare three conditions: manual planning in XR, AI-assisted planning without an accompanying rationale, and AI-assisted planning with constraint results, provenance, and uncertainty information.

Potential measures include the number of valid placement decisions, overlooked constraints, completion time, manual adjustments, subjective workload, and confidence in the resulting plan. A later field evaluation might compare selected virtual placements with the practical installation of the measurement device and the quality of the resulting measurements. The findings will inform the transfer of the mixed-initiative workflow to renovation planning and the review of robot-assisted material application.

\section{Conclusion}

This paper presented an integrated XR--AI approach for sustainable building renovation structured around the stages \emph{Measure}, \emph{Model}, and \emph{Make}. The approach combines multimodal building acquisition, task-dependent digital-twin representations, immersive expert interaction, AI-assisted planning, and the transfer of reviewed plans to physical renovation processes.

The current VR demonstrator integrates point clouds, meshes, CAD models, Gaussian splats, and spatial measurement data within a shared coordinate system. It supports building-scale inspection, cross-sectional views, visualization of temporal measurements, and constrained placement of a virtual U-value measurement device. These functions provide the basis for a planned mixed-initiative workflow in which an AI assistant proposes and ranks candidate plans, deterministic functions verify explicit constraints, and experts inspect and revise the results in XR.

Future work will focus on integrating thermal and additional diagnostic data, implementing the tool-based AI interface, and evaluating how spatial explanations, provenance, and uncertainty affect expert decision-making both in VR and in-situ in AR. The same principles will subsequently be transferred to renovation planning and the immersive review of simulated robot trajectories and material-application processes.

\section{Acknowledgements}
Generative AI (OpenAI ChatGPT-5.5 and Google Gemini 3.5) was used to assist with language editing and to improve the flow and readability of the manuscript. The authors reviewed and assume full responsibility for the content of this article. This research is funded through the project 4C: CollaborAItive Construction Campus Coburg. Federal Ministry of Research, Technology and Space, Germany. 2026-2029. 


\balance

\bibliographystyle{abbrv-doi}

\bibliography{template}
\end{document}